\documentclass[twocolumn,superscriptaddress,amsmath,amssymb,floatfix]{revtex4-2}
\usepackage{graphicx}
\usepackage{booktabs}
\usepackage{bm}
\usepackage[colorlinks=true,linkcolor=blue!50!black,citecolor=blue!50!black,urlcolor=blue!50!black]{hyperref}
\usepackage{xcolor}

\newcommand{\proj}[1]{|#1\rangle\langle#1|}

\newcommand{\cref}[1]{\ref{#1}}
\newcommand{\Cref}[1]{\ref{#1}}
\newcommand{\CompCite}{~\cite{Companion}}

\newcommand{\IcoLowplain}{2.4112}

\newcommand{\KagBowtieTL}{1.330(1)}
\newcommand{\SuTwoKagWidthPct}{$35.1(3)\%$}

\newcommand{\LetterAbstract}{A state can be separable across every bipartition and yet entangled. T\'oth et al.\ established that Heisenberg and XY rings and all-to-all clusters of up to nine spins are PPT (positive under partial transposition) across every bipartition, but per-cut separability only for three spins, where a $U^{\otimes3}$ symmetry makes PPT equivalent to separability. We show that already at six spins the two properties part company. For all-to-all Heisenberg clusters of any size $N$ we give the partial transpose of every cut in closed form. At $N=6$ every cut is PPT from $T_*=\KnPPTsix J$, a $3|3$ cut stays entangled up to $3J/\ln5=\KnBH J$, and full separability begins only at $T_{\rm SSI}=\KnSSIsix J$; for $T_*\le T<3J/\ln5$ every cut is PPT and a $3|3$ cut is entangled, and for $3J/\ln5\le T<T_{\rm SSI}$ the state is separable across every cut and not fully separable. Full separability sets in exactly at the spin-squeezing bound for up to \KnFaceNmax\ spins, and we prove the separable-but-not-fully-separable window up to \KnMomNmax\ spins, with relative width at least \KnPolyTopLo\% at $N=\KnMomNmax$. In zero-field Heisenberg lattices a triangle is in this regime exactly when $-3/20\le\langle\mathbf S_i\cdot\mathbf S_j\rangle<-1/8$.}
\newcommand{\SuTwoKagWin}{$0.917(2)J\le T<1.239(1)J$}

\newcommand{\KnNmax}{9}

\newcommand{\KnWidthMax}{68.5}
\newcommand{\KnWidthFour}{36.4}
\newcommand{\KnWidthSix}{53.6}
\newcommand{\KnBH}{1.864005}
\newcommand{\KnPPTsix}{1.854398}
\newcommand{\KnPPTsixPct}{0.52}
\newcommand{\KnSSIsix}{2.862265}
\newcommand{\KnFaceNmax}{34}
\newcommand{\KnFaceNmaxPlus}{35}
\newcommand{\KnFaceNmaxWord}{thirty-four}

\newcommand{\KnCutGapMax}{8.1\times10^{-5}}

\newcommand{\KnPPTentN}{5, 6, 7, 8, 9}
\newcommand{\KnPPTentPct}{$0.012\%$, $0.518\%$, $0.010\%$, $0.148\%$, $0.052\%$}

\newcommand{\KnPPTentEight}{0.15}

\newcommand{\KnEntFive}{1.587600}
\newcommand{\KnCutFive}{1.587606}

\newcommand{\KnEntSeven}{2.087208}
\newcommand{\KnCutSeven}{2.087220}

\newcommand{\KnEntEight}{2.352248}
\newcommand{\KnCutEight}{2.352257}

\newcommand{\KnEntNine}{2.587766}
\newcommand{\KnCutNine}{2.587977}

\newcommand{\KnLargeNmax}{2000}

\newcommand{\KnPPTsharpNmax}{4000}

\newcommand{\KnWinThree}{18.8}
\newcommand{\KnWinTen}{70.1}
\newcommand{\KnWinHundred}{96.8}

\newcommand{\KnPPTentBigNmin}{10}
\newcommand{\KnPPTentBigNmax}{40}
\newcommand{\KnPPTentBigN}{10\le N\le20}
\newcommand{\KnPPTentBigEvenMax}{30}
\newcommand{\KnPPTentBigMin}{0.023}
\newcommand{\KnPPTentBigMax}{0.132}

\newcommand{\KnTightOpenMax}{2.8\times10^{-4}}

\newcommand{\KnMomNmax}{40}
\newcommand{\KnMomNmin}{10}

\newcommand{\KnPolyGapMax}{1.6\times10^{-3}}
\newcommand{\KnPolyGapMaxPct}{0.16}

\newcommand{\KnPolyWidthDiff}{0.06}

\newcommand{\KnPolyTopLo}{92.1}

\newcommand{\KnMomWidthFiveMin}{44.3}

\newcommand{\SymNeed}{11}
\newcommand{\SymTot}{72}

\newcommand{\DataAvailShort}{The exact certificates, witnesses and interval proofs, independent verification scripts, data and code that support the findings of this Letter and of Ref.~\cite{Companion} are openly available at \url{https://github.com/tsiendragon/pimatrix-thermal-multipartite-entanglement}.}

\newcommand{\IcoGapPctplain}{0.0041\%}

\newcommand{\IcoRhombusPPTplain}{2.84}

\newcommand{\TetPPTtwoplain}{1.366675}

\newcommand{\IntClaimLoplain}{2.3615}
\newcommand{\IntClaimHiplain}{2.4101}

\newcommand{\FullAllTplain}{2.4113}

\newcommand{\XyPPTexactplain}{2.5575719}
\newcommand{\XySSIexactplain}{3.0886480}

\begin{document}

\title{Exact Edges of Thermal Entanglement Invisible to Every Bipartition in Spin Clusters}

\author{Lilong Qian}
\email{qian.lilong@u.nus.edu}
\affiliation{Independent Research, Singapore}
\author{Teng Zhang}
\email{zhangteng@gxu.edu.cn}
\affiliation{Guangxi University, Nanning, China}

\begin{abstract}
\LetterAbstract
\end{abstract}

\maketitle

\emph{Introduction.}---A state can be separable across every bipartition and yet entangled, carrying entanglement that no cut can see. Deciding separability is NP-hard in general~\cite{Gur03,Gha10}, and the standard tests, the positive-partial-transpose (PPT) criterion~\cite{Peres96,Hor96} and the symmetric-extension hierarchy~\cite{DPS04,DPS05}, prove entanglement only when they fail, so proving separability requires an explicit certificate, such as a decomposition into product states~\cite{Qian18,QC19,CCQS19,QCC20,QC21}.

Such states exist~\cite{DCT99,DC00,ABLS01,UPB99}, and symmetric states can be PPT across every bipartition and entangled~\cite{Tura12,Aug12}. The two properties differ operationally: PPT across a cut excludes distillation there but admits bound entanglement that still carries secret key~\cite{HHHO05}, whereas separability excludes every resource that needs entanglement across the cut. In thermal equilibrium, T\'oth et al.\ found Gibbs states of Heisenberg and XY rings and of all-to-all clusters of up to nine spins that are PPT across every bipartition and violate spin-squeezing inequalities, and tabulated both temperatures for the clusters~\cite{Toth07,Toth09}; see also Refs.~\cite{Patane07,Ferraro08,Cavalcanti10}. Separability across the cuts followed only for the three-spin Heisenberg ring, whose $U^{\otimes3}$ symmetry makes PPT across a cut equivalent to separability~\cite{EW01,Toth07}; for a four-spin model, symmetric-extension tests of every cut reproduced the PPT thresholds~\cite{Toth07}, and for thermal graph states on trees PPT across every bipartition implies full separability~\cite{Kay10}. Two questions remained open: whether these states are separable across their cuts, which PPT does not imply in general~\cite{Hor97}, and whether they become fully separable where the spin-squeezing inequality stops detecting their entanglement.

We answer both for whole clusters, and the answers differ from the three-spin case from five spins on. In clusters with all-to-all Heisenberg exchange, $H_N=J\sum_{i<j}\mathbf S_i\cdot\mathbf S_j=\frac J2(\mathbf S^2-\frac{3N}4)$, symmetry reduces every cut to Heisenberg dimers, whose partial transpose we give in closed form. For every cluster size, the PPT temperature $T_*(N)$ is exactly the binding temperature of the largest block, close to $NJ/4$, and every Gibbs state is PPT across every cut from $T_*(N)$ on and not fully separable up to the spin-squeezing temperature $T_{\rm SSI}(N)$, close to $NJ/2$. At $N=6$ the three temperatures separate: $T_*(6)=\KnPPTsix J$, $3J/\ln5=\KnBH J$, and $T_{\rm SSI}(6)=\KnSSIsix J$. Every cut is PPT from $T_*$, a $3|3$ cut is entangled for $T_*<T<3J/\ln5$, and the state is separable across every cut but not fully separable for $3J/\ln5\le T<T_{\rm SSI}$. Full separability sets in exactly at the spin-squeezing temperature for up to \KnFaceNmaxWord\ spins, so the spin-squeezing inequality is exact there. Separability across the cuts sets in exactly at the PPT temperature for up to four spins, but above it for every size from five to twenty and every even size up to thirty: there every cut is PPT and the state is nevertheless entangled across a balanced cut, over \KnPPTsixPct\% of the temperature for six spins, where the edge is exactly $3J/\ln5$, and \KnPPTentEight\% for eight. We prove separability across every cut without full separability for every $N\le\KnMomNmax$, with a window of relative width at least \KnPolyTopLo\% at $N=\KnMomNmax$.

The proofs combine symmetry with explicit certificates from the companion article~\cite{Companion}, described below. Mixtures of pairs of spin coherent states, whose weights solve a truncated moment problem, and product-state certificates for the largest blocks extend the proof of the window to every cluster of up to \KnMomNmax\ spins, with its lower edge within $\KnPolyGapMaxPct\%$ of the PPT temperature from ten spins on.

Without symmetry, the same certificates bracket both edges for the reduced state of a face of an icosahedral molecule; in Heisenberg lattices one correlation decides the regime for the reduced state of every elementary triangle.

\begin{figure}[t]
\centering
\includegraphics[width=\columnwidth]{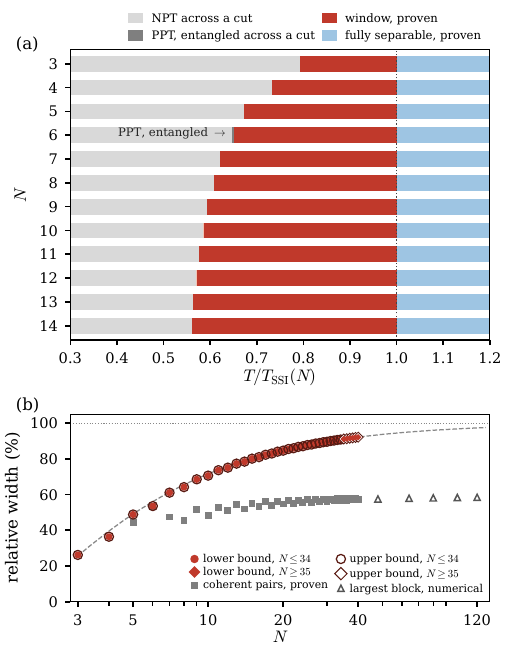}
\caption{\label{fig:kn}Whole Gibbs states of all-to-all Heisenberg clusters $H_N=J\sum_{i<j}\mathbf S_i\cdot\mathbf S_j$. (a)~Temperature on the scale of $T_{\rm SSI}(N)$, where $\langle\mathbf S^2\rangle=N/2$; below it full separability fails~\cite{Toth05}. Light gray: NPT across a cut; dark gray: every cut PPT, entangled across a balanced cut, $\KnPPTsixPct\%$ of $T$ for $N=6$ (for $N=5$, $7$, $8$, $9$ too narrow to be seen); red: separable across every cut and not fully separable, proven, with lower edge exact for $N=3,4,6$ and located to a relative $\KnCutGapMax$ for $N=5$, $7$, $8$, $9$ and $\KnTightOpenMax$ for $N\ge10$; blue: fully separable, proven exactly from $T_{\rm SSI}$. (b)~Relative width of the window $[T_-,T_{\rm SSI})$, with $T_-$ the separability edge of the cuts: filled symbols are proven lower bounds from $T_{\rm cut}$; open symbols are upper bounds from the entanglement edge of a balanced cut or, where none is computed, from $T_*$, which coincide for $N=3$, $4$, $6$ and differ by at most $\KnPolyWidthDiff\%$ for $N\ge10$. Circles: $N\le\KnFaceNmax$, where full separability from $T_{\rm SSI}$ is proven; diamonds: $\KnFaceNmaxPlus\le N\le\KnMomNmax$, where it is not, so that the two diamonds bracket the width truncated at $T_{\rm SSI}$. Squares: proven lower bounds from coherent-pair mixtures alone; triangles: the same for the largest block alone, numerical; dashed: asymptotic estimate from Eq.~\eqref{eq:asym}.}
\end{figure}

\emph{Exchange symmetry.}---Let $\rho$ be a state of qubits $A$, $B$, $C$ that commutes with the swap of $B$ and $C$, so that $\rho=\rho_t+\rho_s$ on the triplet and the singlet of $BC$. The singlet part is $\sigma_A\otimes\proj{s}$, a product, and $\rho_t$ acts on $\mathbb C^2\otimes\mathbb C^3$, where PPT implies separability~\cite{Hor96}. Partial transposition of $A$ keeps both parts on their subspaces, so $\rho$ is separable across $A|BC$ if and only if it is PPT across this cut. This applies whenever symmetries exchange two of three spins, as in the XY ring of Ref.~\cite{Toth07}, $H=J\sum_{i<j}(\sigma^x_i\sigma^x_j+\sigma^y_i\sigma^y_j)=2J(\mathbf S^2-S_z^2)-3J$ with $\mathbf S=\sum_i\bm\sigma_i/2$. Its cuts are PPT exactly for $T\ge T_{\rm PPT}=\XyPPTexactplain J$. Averaging over rotations about the $z$ axis, permutations and spin flips reduces its states to $\langle\mathbf S^2\rangle$ and $\langle S_z^2\rangle$, and three averaged product states span a triangle that contains the Gibbs state exactly when $\langle\mathbf S^2\rangle\ge3/2$, for $T\ge T_{\rm SSI}=\XySSIexactplain J$\CompCite. The ring is thus separable across every cut and not fully separable exactly for $T_{\rm PPT}\le T<T_{\rm SSI}$, which makes the numerical edges $2.56J$ and $3.08J$ of Ref.~\cite{Toth07} exact.

\emph{All-to-all clusters.}---In $H_N=J\sum_{i<j}\mathbf S_i\cdot\mathbf S_j=\frac J2(\mathbf S^2-\frac{3N}4)$ every spin couples equally to every other: the triangle for $N=3$, the tetrahedron for $N=4$, and the isotropic Lipkin--Meshkov--Glick model~\cite{LMG65} for larger $N$. Permutations of the spins on each side of a cut and global rotations decompose the Gibbs state into blocks labeled by the total spins $j_A\le j_B$ of the two sides. Each block is the Gibbs state of a Heisenberg dimer of spins $j_A$ and $j_B$ at the same temperature, and the cut is separable, or PPT, if and only if every block is\CompCite. Recoupling gives the partial transpose of an SU(2)-invariant dimer state: on the channel $K=s-1$, $s=j_A+j_B$, its eigenvalue reduces to
\begin{equation}\label{eq:bind}
\lambda_{s-1}\propto\sum_Jq_J\frac{w_J}{2J+1}\bigl[J(J+1)-c\bigr],
\end{equation}
with a positive prefactor and $c=s/2+(j_B-j_A)^2(2s+1)/(2s)$, where $q_J$ is the distribution of total spin in the product $|j_A,j_A\rangle|j_B,-j_B\rangle$ of antiparallel stretched states. For the Gibbs state, $w_J\propto(2J+1)e^{-J(J+1)/(2T)}$ with $T$ in units of the coupling, so $\lambda_{s-1}$ has the sign of an average of $J(J+1)$ that increases with $T$, and it changes sign exactly once, at $T_*(j_A,j_B)$; a tridiagonal matrix with positive off-diagonal entries and eigenvalues $J(J+1)$ then gives the whole spectrum\CompCite. PPT therefore persists at all higher temperatures once reached, and the channels with $s-K$ even never become negative. We write $T_*(N)$ for the binding temperature of the largest block of a balanced cut.

For SU(2)-invariant states of a spin $1/2$ and any spin, and of two spins $1$, PPT is equivalent to separability~\cite{Sch03,Bre05}. The tetrahedron is therefore separable across every cut exactly from $T_{2|2}=\TetPPTtwoplain J$, and fully separable exactly from $3J/\ln5=\KnBH J$, where $\langle\mathbf S^2\rangle$ reaches $2$\CompCite. For two spins $3/2$ PPT no longer suffices. Breuer showed that such SO(3)-invariant states are separable if and only if they are PPT and $w_2\ge w_0$~\cite{Bre05}, the second condition being positivity under the Breuer--Hall map~\cite{Bre06,Hal06}; for the Gibbs state this holds exactly from $3J/\ln5$, although the dimer is PPT from $T_*=\KnPPTsix J$. The six-spin cluster thus becomes separable across every cut exactly at $3J/\ln5$, the other blocks being separable at lower temperatures\CompCite. Between $T_*$ and $3J/\ln5$ every cut is PPT, as Ref.~\cite{Toth09} found, and yet the state is entangled across the $3|3$ cuts. The same happens for $N=5$, $7$, $8$ and $9$. There the largest block of the balanced cut, $(1,3/2)$, $(3/2,2)$, $(2,2)$ or $(2,5/2)$, has no symmetric extension to two or three copies of one spin that is PPT across every split, for every $T$ from the PPT temperature up to $T_{\rm ent}=\KnEntFive$, $\KnEntSeven$, $\KnEntEight$ and $\KnEntNine$; we prove this with dual certificates of the symmetric-extension hierarchy~\cite{DPS04}, verified in exact rational arithmetic, and the same method reproduces $3J/\ln5$ to $2\times10^{-7}$\CompCite. Conversely, SU(2) averages of explicit product states span polytopes that contain the Gibbs states of the blocks at every temperature above $T_{\rm cut}=\KnCutFive$, $\KnCutSeven$, $\KnCutEight$ and $\KnCutNine$, which interval arithmetic proves\CompCite. The PPT entangled ranges are \KnPPTentPct{} of $T$ for $N=\KnPPTentN$. The same certificates prove PPT entangled ranges of $\KnPPTentBigMin\%$ to $\KnPPTentBigMax\%$ for $\KnPPTentBigN$ and even $N\le\KnPPTentBigEvenMax$, and product-state certificates locate the separability edge of the cuts within a relative $\KnTightOpenMax$ for $\KnPPTentBigNmin\le N\le\KnPPTentBigNmax$\CompCite.

\emph{Full separability.}---For product states with Bloch vectors $\mathbf n_i$, $\langle\mathbf S^2\rangle=N/2+\lvert\sum_i\mathbf n_i\rvert^2/4$, so fully separable states obey $\langle\mathbf S^2\rangle\ge N/2$, the optimal spin-squeezing inequality for these states~\cite{Toth05,Toth09}, and the Gibbs state is not fully separable below $T_{\rm SSI}(N)$, where $\langle\mathbf S^2\rangle=N/2$. We prove that it is fully separable for every $T\ge T_{\rm SSI}(N)$ and $N\le\KnFaceNmax$. Averaging over rotations and permutations reduces a state to its weights $x_S$ of total spin $S$. Product states with $\sum_i\mathbf n_i=0$ have $\langle\mathbf S^2\rangle=N/2$, so their weights lie on the face of the simplex where the inequality is tight. We assemble such configurations exactly from rational unit vectors and a closing pair $-\mathbf s/2\pm\sqrt D\,\mathbf w$, and ball arithmetic shows that the Gibbs weights, a mixture of a point on this face and the maximally mixed state with a weight non-negative exactly for $T\ge T_{\rm SSI}$, lie in the hull of the configuration weights just above $T_{\rm SSI}$, general product states covering all higher temperatures. The computation scales polynomially with $N$\CompCite. For these clusters, as for the XY ring, the spin-squeezing inequality is therefore necessary and sufficient for full separability, and the window is $[T_{\rm cut},T_{\rm SSI})$ (Fig.~\ref{fig:kn}). It widens from $26.2\%$ for $N=3$ to $\KnWidthFour\%$ for $N=4$, exactly $\KnWidthSix\%$ for $N=6$ and at least $\KnWidthMax\%$ for $N=\KnNmax$.

\emph{Large clusters.}---A Weierstrass product for $q_J$ gives an explicit temperature above which a dimer is PPT. Maximized over the blocks of size $j_A+j_B\le N/2$, it is bounded by a rational function $U(N/2)=N/4+1/3+41/(180N)+O(N^{-2})$, so $T_*(N)\le U(N/2)$ for every $N\ge3$. Combined with a chord bound along the path from the maximally mixed state, this proves, in ball arithmetic up to $N=\KnPPTsharpNmax$ and with Taylor models beyond, that for every $N\ge3$ every cut is PPT exactly from $T_*(N)$\CompCite. The weights of total spin have the same factorial form, and bounds on it show that $\langle\mathbf S^2\rangle<N/2$ at $T=U(N/2)$ for every $N\ge3$. Every Gibbs state of $H_N$ is thus PPT across every cut, and not fully separable, for $T_*(N)\le T<T_{\rm SSI}(N)$, a range of relative width $(T_{\rm SSI}-T_*)/T_*$, bounded with $U$ by at least $\KnWinThree\%$ for $N=3$, $\KnWinTen\%$ for $N=10$ and $\KnWinHundred\%$ for $N=100$\CompCite. An expansion in $1/N$ gives
\begin{equation}\label{eq:asym}
T_{\rm SSI}=\tfrac N2-\tfrac5{36}+O(N^{-1}),\quad T_*(N)=\tfrac N4+\tfrac13+O(N^{-1}),
\end{equation}
in units of $J$, which the exact sums confirm up to $N=\KnLargeNmax$\CompCite; the PPT range never closes, and by this expansion its relative width approaches $100\%$; with the Kac normalization $J\to J/N$ the edges tend to $J/4$ and $J/2$. Averaged over rotations, the pair $|j_A,\mathbf n\rangle|j_B,\mathbf n'\rangle$, $j_A\le j_B$, with $\mathbf n\cdot\mathbf n'=1-2y$ has weights $w_J(y)$ that are polynomials of degree $2j_A$ in $y$. Mixtures of such pairs therefore realize exactly those weights whose coefficients in the monomial basis are the moments of a positive measure on $[0,1]$, a truncated Hausdorff moment problem decided by two Hankel matrices~\cite{KN77}. Interval arithmetic proves them positive definite for every block with $N\le\KnMomNmax$ above a temperature that depends on the block, which already gives windows of relative width at least $\KnMomWidthFiveMin\%$. For the largest blocks, product-state certificates do better: for $\KnMomNmin\le N\le\KnMomNmax$ every cut is separable for $T\ge T_{\rm cut}(N)$, at most a relative $\KnPolyGapMax$ above $T_*$\CompCite, so the window covers the PPT range up to this precision, with relative width at least $\KnPolyTopLo\%$ for $N=\KnMomNmax$ [Fig.~\ref{fig:kn}(b)].

\emph{Without symmetry.}---When no symmetry decides the cuts, explicit certificates do: decompositions into filtered separable balls and product states found by second-order cone programming and checked in exact rational arithmetic, exactly verified symmetric-extension witnesses, and a chord bound that extends both properties to temperature intervals~\cite{Companion}. For a face of the icosahedral Ising molecule of Ref.~\cite{Parez24}, $H=J\sum_{\langle ij\rangle}\sigma^x_i\sigma^x_j-h\sum_i\sigma^z_i$ with $J=1$ and $h=3$, they prove that the three-spin reduced state is separable across every bipartition and not fully separable for every $T\in[\IntClaimLoplain,\IntClaimHiplain]$, entangled at $T=\IcoLowplain$ and fully separable for every $T\ge\FullAllTplain$, consistent with the value $2.5$ of Ref.~\cite{Parez24}, which locates the end of its entanglement to $\IcoGapPctplain$. This window belongs to the reduced state: two adjacent faces are NPT up to $T=\IcoRhombusPPTplain$. In \SymNeed\ of \SymTot\ further three-spin windows, with bond disorder, a modulated bond, a Dzyaloshinskii--Moriya interaction or two bonds only, some cut lacks exchange symmetry, and separability across it rests on the certificates\CompCite.

\begin{figure}[t]
\centering
\includegraphics[width=\columnwidth]{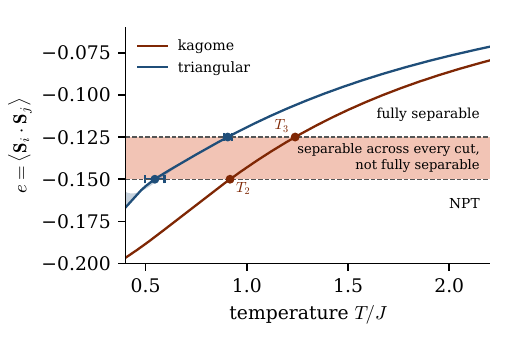}
\caption{\label{fig:mech}Energy per bond $e=\langle\mathbf S_i\cdot\mathbf S_j\rangle$ of the spin-$1/2$ Heisenberg antiferromagnet on the kagome and triangular lattices in the thermodynamic limit, from the triangle-based numerical linked-cluster expansion up to seven triangles; bands: difference to six triangles. The reduced state of an elementary triangle is NPT across every cut below the shaded band, separable across every cut but not fully separable inside it, $-3/20\le e<-1/8$, and fully separable above it. Dots: the edges $T_2$ and $T_3$; their uncertainties are spreads over orders, resummations and a site-based expansion, not error bounds~\cite{Companion}.}
\end{figure}

\emph{Heisenberg lattices.}---In any state invariant under spin rotations and time reversal, three spins that a symmetry permutes cyclically are in a state of the family classified by Eggeling and Werner~\cite{EW01}, fixed by $e=\langle\mathbf S_i\cdot\mathbf S_j\rangle$\CompCite. For the Heisenberg antiferromagnet on the kagome and triangular lattices the reduced state of every elementary triangle is therefore NPT across every cut for $e<-3/20$, separable across every cut but entangled for $-3/20\le e<-1/8$, and fully separable for $e\ge-1/8$; $e(T)$ reaches $-3/20$ at $T_2$ and $-1/8$ at $T_3$. The upper edge is the separable bound of the energy witness~\cite{DDB04,Toth05,GT06}, the lower one the partial-transpose boundary of the Eggeling--Werner family; periodic clusters with the full lattice symmetry, and every limit of their triangle states, satisfy the hypotheses. If $e(T)$ is continuous in this limit, a window exists whenever the ground-state value $e_0<-1/8$, with $T_2>0$ whenever $e_0<-3/20$. On the kagome lattice a dimer covering by singlets gives $e_0\le-3/16$, so $T_2>0$; on the triangular lattice the bounds are weaker, and $T_2>0$ rests on the numerical value $e_0\approx-0.18$\CompCite. Linked-cluster expansions built from triangles~\cite{Rigol06,Rigol07} place the window (Fig.~\ref{fig:mech}) at \SuTwoKagWin\ on the kagome lattice, a relative width of \SuTwoKagWidthPct, and indicate $0.55(5)J\le T<0.91(2)J$ on the triangular lattice, where the expansion oscillates. The same expansion shows that the reduced state of the five-spin bow-tie of two corner-sharing triangles stays NPT up to $\KagBowtieTL J$, above $T_3$, so the lattice Gibbs state is NPT across a bipartition throughout the window. Here the regime is a property of the triangle: its entanglement is invisible to every bipartition of the triangle, and larger regions carry entanglement across their cuts, as in the negativity of lattice bipartitions~\cite{Sherman16}.

\emph{Discussion.}---In whole clusters with all-to-all exchange, the cut-separable and fully separable cones separate over windows whose lower edges are located exactly or to a fraction of a percent up to $\KnMomNmax$ spins, with relative width at least $\KnPolyTopLo\%$ at $N=\KnMomNmax$; the PPT range from $T_*$ to $T_{\rm SSI}$, in which every cut is PPT and the state is entangled, widens to $100\%$ by the expansion of Eq.~\eqref{eq:asym}. Where full separability is proven, for $N\le\KnFaceNmax$, the upper edge is the spin-squeezing temperature; the lower edge is the PPT temperature only up to four spins. In an isotropic magnet, $[H,\mathbf S]=0$, and $\langle\mathbf S^2\rangle=3T\chi/(g\mu_B)^2$ in zero field ($k_B=1$), so the susceptibility witnesses the entanglement up to the upper edge~\cite{Toth05,WVB05,BVZ06}, and for the all-to-all clusters with $N\le\KnFaceNmax$ it locates the end of entanglement exactly. The lower edge rests on the model and its symmetries; within the model $\langle\mathbf S^2\rangle$ grows with $T$, and every cut is PPT and the state entangled for $\sigma_NN\le\langle\mathbf S^2\rangle<N/2$, with $\sigma_N$ falling from $9/20$ at $N=3$ towards $3/8$\CompCite. For the equilateral spin-$1/2$ triangle molecule Cu$_3$(O$_2$C$_{16}$H$_{23}$)$_6\cdot1.2$C$_6$H$_{12}$, whose doublet--quartet gap is $28$ to $36.5\,$meV~\cite{Stone07}, the Heisenberg model puts the window between $234$ and $386\,$K, depending on the gap\CompCite.

Three limitations remain. First, the certificates need product-state optimization and a cone program on the subsystem, which limits them to a few spins without symmetry. Second, for every $N$ we prove a PPT range that is not fully separable, but separability across the cuts only up to $\KnMomNmax$ spins and full separability exactly from $T_{\rm SSI}$ only up to $\KnFaceNmax$ spins, which we conjecture for every $N$. Third, the lattice windows rest on linked-cluster estimates and on continuity of $e(T)$.

\emph{Data availability.}---\DataAvailShort

\emph{Uniform thermal window.}---In the Kac normalization
$H=(J/N)\sum_{i<j}\mathbf s_i\cdot\mathbf s_j$ (not the normalization $H_N$
used above), the Gibbs state is separable across every bipartition and not
fully separable for every $N\ge10^{12}$ and every
$t=T/J\in[49/100,99/200]$; in the normalization above this is
$T/J\in[49N/100,99N/200]$.  At $N=6$, with the unnormalized cluster
Hamiltonian and a single-bond defect of relative strength at most $10^{-5}$,
two closed windows are certified: one at $t\simeq1.8592$ where every cut is PPT
but a $3|3$ cut is entangled, and one at $t\simeq2.3$ where every cut is
separable but the state is not fully separable.  These are model certificates,
not tight edges, and no experimental realization is claimed.

\bibliography{refs}

\clearpage
\section*{Preprint appendix}
This appendix gives the shared proof of the uniform
window and the certified $N=6$ defect windows.


\emph{Uniform all-to-all window.}---Take the Kac-normalized all-to-all
Heisenberg model $H=(J/N)\sum_{i<j}\mathbf s_i\cdot\mathbf s_j$ with $J>0$,
$t=T/J$ and $k_B=1$.  Since
$H=(J/2N)\bigl(\mathbf S^2-3N/4\bigr)$ with
$\mathbf S=\sum_i\mathbf s_i$, the Gibbs operator is, up to a scalar,
$\exp[-\mathbf S^2/(2Nt)]$, and the Casimir eigenvalue on total spin $J$ is
$J(J+1)$.  Then for every integer $N\ge N_0=10^{12}$ and every
$t\in[a,b]=[49/100,99/200]$, the Gibbs state is separable across every
bipartition and yet not fully separable.  The value $N_0$ is a sufficient
bound, not the minimal size, and the interval is not claimed to be sharp.
Here $H$ is Kac-normalized, with the coupling scaled by $1/N$.  In the
normalization $H_N=J\sum_{i<j}\mathbf s_i\cdot\mathbf s_j$ used for the
finite clusters below, the same window is
$T/J\in[49N/100,99N/200]$.

\emph{Reduction to dimer blocks.}---For a cut $A|B$, decompose
$\mathcal H_A=\bigoplus_j(V_j\otimes W_{A,j})$ into local SU(2) irreducibles
$V_j$ and multiplicities $W_{A,j}$, and likewise for $B$.  The Gibbs operator
is block diagonal in the local labels and acts as the identity on the
multiplicity factors, so each normalized block is the Gibbs state of a
Heisenberg dimer of spins $j_A,j_B$ tensored with the maximally mixed
multiplicity state; the full state is a classical mixture of these blocks with
local orthogonal labels.  Hence it suffices that every dimer block be
separable.  With $j_A\le j_B$ and $s=j_A+j_B\le N/2$, the inverse temperature
of a block is
\begin{equation}\label{eq:window-tau}
\tau=\frac{1}{2Nt}\le\frac{1}{4st}\qquad(s>0),
\end{equation}
and all estimates below are uniform in the imbalance $j_B-j_A$ and in the cut.

\emph{Large blocks: coherent channels and the exact residual.}---Let
$p=2j_A$, $q=2j_B$, $\delta=q-p$, $s=j_A+j_B$, $x=s+2$ and
$D=(p+1)(q+1)\le x^2$; consider $s\ge2000$.  Put $y=(1-\cos\theta)/2$ and
label the total-spin channels by $J=\delta/2+k$, $0\le k\le p$.  In the
finite angular-momentum space, let $f_J(y)=\langle\psi_y|\Pi_J|\psi_y\rangle$, where $\psi_y$ is the normalized coherent product with relative angle $\theta$ and $\Pi_J$ is the spin-$J$ projector. Thus $\sum_J f_J(y)=1$; these polynomials have degree at most $p$ and satisfy the Casimir equation
\begin{equation}\label{eq:window-casimir}
\mathcal Af_J=J(J+1)f_J,\qquad
\mathcal A=y^2(1-y)\partial_y^2
+\bigl[-(p+q)y+(p+q-1)y^2\bigr]\partial_y
+s(s+1)-pq\,y,
\end{equation}
with the elementary action
\begin{equation}\label{eq:window-action}
\mathcal A y^j=(s-j)(s-j+1)y^j-(p-j)(q-j)y^{j+1}.
\end{equation}
Writing $h=\delta+k$, $r=p-k$ and
$f_J(y)=y^r\sum_{i=0}^{h}B_{h-i}(1-y)^{h-i}y^i$, the coefficients obey
\begin{equation}\label{eq:window-coeff}
\frac{B_{h-i}}{B_h}
=\frac{(h)_{\underline i}^{\,2}}{(k+h)_{\underline i}\,i!},
\qquad
\frac{[y^{r+n}]f_J}{B_h}
=(-1)^n\binom{h}{n}\frac{(k)_{\underline n}}{(k+h)_{\underline n}},
\end{equation}
where $(a)_{\underline n}=a(a-1)\cdots(a-n+1)$; the second identity is an
inclusion--exclusion count, gives the adjacent ratio
$-{(k-n+1)(h-n+1)}/[{n(k+h+1-n)}]$, and vanishes for $n>k$, so the degree
is at most $p$.  Equivalently the adjacent ratio follows from
$E_r-E_{r+n}=n(2J+1-n)$ in \eqref{eq:window-casimir}.  These are exact
finite identities, not asymptotic approximations.

\emph{Heating positivity, and why cooling needs its own argument.}---For
$u\ge0$ the operator $e^{u\mathcal A}$ preserves nonnegativity on
polynomials of degree at most $p$ on $[0,1]$: after subtracting a constant
$K>\max V$ from the zero-order potential and adding $\epsilon e^u$ to the
solution, a first interior zero would force the time derivative to be
strictly positive, while at $y=0$ both derivative coefficients vanish and at
$y=1$ the second-order coefficient vanishes with drift $-1$.  Consequently,
if a block is a coherent-pair mixture at inverse temperature $\tau_0$, then
at $\tau_1\le\tau_0$ the functional
$\ell_1(g)=\ell_0(e^{u\mathcal A}g)/\ell_0(e^{u\mathcal A}1)$ with
$u=\tau_0-1/(2Nt_1)\ge0$ is again a coherent-pair mixture with the same
Gibbs weights $w_J(t_1)$. Thus a coherent-pair mixture representation propagates to higher temperature.  The cooling direction is an antidiffusion and is not covered
by this argument; it is treated by the finite truncation below.

\emph{Cooling: adjoint truncation, waiting times, endpoint flux.}---Let
$a(y),b(y),V(y)$ denote the diffusion, drift and potential coefficients of
$\mathcal A$.  Integration by parts gives
$\int_0^1 f\,\mathcal A g=\int_0^1(\mathcal A^*f)g$ with boundary term
$[afg'+(bf-(af)')g]_0^1=0$, because $a$ vanishes at both endpoints and
$b=a'$ there.  Directly,
\begin{equation}\label{eq:window-adjoint}
\mathcal A^*y^j=(s+j+1)(s+j+2)y^j-(p+j+2)(q+j+2)y^{j+1}.
\end{equation}
Set $c_0(0)=1$, $c_{j>0}(0)=0$ and
\begin{equation}\label{eq:window-recursion}
c_0'=-(s+1)(s+2)c_0,\qquad
c_j'=-(s+j+1)(s+j+2)c_j+(p+j+1)(q+j+1)c_{j-1}.
\end{equation}
All finite-order coefficients are nonnegative, but for
$f_M=\sum_{j=0}^M c_jy^j$ the exact residual is
\begin{equation}\label{eq:window-residual}
\partial_\tau f_M
=-\mathcal A^*f_M-(p+M+2)(q+M+2)c_M\,y^{M+1}.
\end{equation}
Hence nonnegative coefficients alone do not represent the Gibbs moments:
the monomial $y^r$ loses the term
$(p+M+2)(q+M+2)c_M/(M+r+2)$, and with
$D_j=(s+j+1)(s+j+2)$ the ratio of successive coefficients is
\begin{equation}\label{eq:window-ratio}
\frac{h_j}{h_{j-1}}
=\frac{(p+j+1)(q+j+1)}{(s+j+1)(s+j+2)}
=1-\frac1j+O_{p,q}(j^{-2}),
\end{equation}
which does not vanish.

To locate the missing mass, set $h_0=1$,
$h_j/h_{j-1}=(p+j+1)(q+j+1)/D_j$ and $c_j=h_ju_j$ (the $h_j$ are constants).
Then $u_{-1}=0$ and
\begin{equation}\label{eq:window-waiting}
u_j'=D_j(u_{j-1}-u_j).
\end{equation}
If $X_j\sim\mathrm{Exp}(D_j)$ are independent and
$S_j=\sum_{i=1}^{j}X_i$, then
$u_j(\tau)=\Pr(S_j\le\tau<S_j+X_0)$.  Since
$\mathbb E S_j=\sum_{i=1}^{j}D_i^{-1}$ is bounded,
$S_j\uparrow S_\infty<\infty$ almost surely, so $u_j\uparrow u_\infty$ and
$u_\infty(\tau)>0$ for every $\tau>0$: a sufficiently far tail sum is below
$\tau/2$ with positive probability, a finite prefix is confined to
$[0,\tau/2]$, and $X_0>\tau$ has positive probability.  Moreover
$jh_j\to H=\Gamma(s+2)\Gamma(s+3)/[\Gamma(p+2)\Gamma(q+2)]\le s+2$.  Also
$0\le u_j\le1$ and $h_j=O_{p,q}(1/j)$, so $f_M\to f_\infty$ in $L^1[0,1]$.
For a bounded polynomial $g$ the truncation deficit is
$(p+M+2)(q+M+2)c_M\int_0^1y^{M+1}g\,dy\to Hu_\infty g(1)$, because the
normalized measures $(M+2)y^{M+1}dy$ concentrate at $y=1$.  Thus every fixed
test monomial sees the same strictly positive endpoint flux $Hu_\infty$, and
for the coherent channel $f_J$,
\begin{equation}\label{eq:window-flux-identity}
w_J(0)e^{-E_J\tau}-\int_0^1f_\infty(y,\tau)f_J(y)\,dy
=f_J(1)\int_0^\tau Hu_\infty(v)e^{-E_J(\tau-v)}\,dv\ \ge0.
\end{equation}
So the truncation underestimates each channel's unnormalized Gibbs weight,
the missing mass sits at $y=1$, and it cannot be discarded on the basis of
pointwise positivity alone.

\emph{Chernoff integral and the flux ball.}---Take $Q=4x^2$.  Since
$D_j=(x+j-1)(x+j)\le(x+j)^2$,
\begin{equation}\label{eq:window-chernoff}
\sum_{j\ge1}\log\Bigl(1+\frac{Q}{D_j}\Bigr)
\ge x\int_1^\infty\log\Bigl(1+\frac4{v^2}\Bigr)dv-\log5
=xB-\log5,
\end{equation}
with $B=4\arctan2-\log5>196/75$ (the integral equals
$4\arctan2-\log5$ by parts, and $\log5<5/3$).  The Chernoff bound
$\Pr(S_\infty\le v)\le\exp(Qv)\prod_j(1+Q/D_j)^{-1}$ gives, for
$0\le v\le\tau$,
\begin{equation}\label{eq:window-uin}
u_\infty(v)\le5e^{-x(B-4x\tau)}.
\end{equation}
Let $R\ge0$ be the block operator whose $J$-sector is the missing weight
divided by $2J+1$, as in \eqref{eq:window-flux-identity}.  Since $H\le x$,
$E_J\ge0$ and $\sum_Jf_J(1)=1$,
\begin{equation}\label{eq:window-flux}
\|R\|_F\le\operatorname{tr}R
 \le 5x\tau\,e^{-x(B-4x\tau)},\qquad
 c_0=e^{-(x-1)x\tau},
\end{equation}
where $c_0$ is the constant term of $f_\infty$ from $c_0'=-(x-1)x\,c_0$.

For $s\ge2000$ one has $x\tau<511/1000$ (because $\tau\le1/(4st)$ and
$t\ge49/100$) and $B-5x\tau>1/20$, so
\begin{equation}\label{eq:window-ball}
\frac{\|R\|_F}{c_0}
 \le 5x\tau\,e^{-x(B-(5x-1)\tau)}
 \le 5x\tau\,e^{-x(B-5x\tau)}
 <3e^{-x/20}<\frac{1}{x^2}\le\frac{1}{D},
\end{equation}
the last comparison using $e^{x/20}\ge(x/20)^6/6!>3x^2$ for $x\ge2002$.
The uniform angular measure contributes $I/D$.  Write the unnormalized
operator as
\begin{equation}\label{eq:window-split}
X=\frac{I}{D}+\frac{R}{c_0}
=\Bigl(1+t\Bigr)\frac{I}{D}+M,\qquad
t=\operatorname{tr}\frac{R}{c_0}\ge0,\quad \operatorname{tr}M=0,
\end{equation}
where $M$ is the Frobenius-orthogonal projection of $R/c_0$ onto the
trace-zero subspace, so $\|M\|_F\le\|R/c_0\|_F$.  The traceless projection
is therefore taken \emph{after} the scalar part has been removed and the
state normalized: the normalized block is
\begin{equation}\label{eq:window-normalized}
\frac{X}{\operatorname{tr}X}
=\frac{I}{D}+\frac{M}{1+t},
\qquad
\Bigl\|\frac{X}{\operatorname{tr}X}-\frac{I}{D}\Bigr\|_F
\le\frac{\|R\|_F}{c_0}<\frac1D\le\frac{1}{\sqrt{D(D-1)}}.
\end{equation}
The last radius is exactly the normalized Gurvits--Barnum separable-ball
radius~\cite{GB02}; the unnormalized $I$-centred ball of radius one is not
used, since $X$ itself is at Frobenius distance of order $\sqrt D$ from $I$.
Thus $X/\operatorname{tr}X$ is separable, hence so is the positive multiple
$X$ and the whole block.  The remaining part $f_\infty-c_0$ is an exact
nonnegative mixture of co-rotating coherent product states.  No closure of
the separable cone under heating and no moment-cone positivity is assumed.

\emph{Small blocks and assembly.}---For $s<2000$ we have
$D\le(s+1)^2\le2001^2$ and $E_J\in[0,s(s+1)]$.  The unnormalized block is
$B=\sum_Je^{-\tau E_J}P_J=I+\Delta$ with
$\|\Delta\|_F\le\tau s(s+1)\sqrt D$ and
$|\operatorname{tr}\Delta|\le\tau s(s+1)D$.  Since the eigenvalues of $B$
lie in $[e^{-\tau s(s+1)},1]$, its trace is at least
$De^{-\tau s(s+1)}$, and the normalized block obeys
\begin{equation}\label{eq:window-small-dist}
\Bigl\|\frac{B}{\operatorname{tr}B}-\frac{I}{D}\Bigr\|_F
\le\frac{\tau s(s+1)e^{\tau s(s+1)}}{\sqrt D}.
\end{equation}
The single sufficient condition
\begin{equation}\label{eq:window-small}
\tau\cdot2000\cdot2001^2<1
\end{equation}
holds for $N\ge10^{12}$ and $t\ge49/100$ (then $\tau\le1.1\times10^{-12}$ and
$\tau s(s+1)<5\times10^{-6}$), and the same normalized separable ball then
applies.  Zero-spin blocks are trivial.  Combining the blocks over all cuts
yields separability of the Gibbs state across every bipartition throughout
$[a,b]$.

\emph{Not fully separable.}---Every fully separable state satisfies
$\langle\mathbf S^2\rangle\ge N/2$: for a product state with Bloch vectors
$\mathbf m_i=\langle\mathbf s_i\rangle$, $\|\mathbf m_i\|\le1/2$ and
\begin{equation}\label{eq:window-ssi}
\langle\mathbf S^2\rangle
=\frac{3N}{4}-\sum_i\|\mathbf m_i\|^2
+\Bigl\|\sum_i\mathbf m_i\Bigr\|^2\ge\frac N2,
\end{equation}
and linearity extends the bound to mixtures.  At $t=b=99/200$ the Gibbs
weights $P_S$, with $M=N/2$ and $S=S_{\min},\dots,M$, are proportional to
\begin{equation}\label{eq:window-weights}
P_S\propto(2S+1)^2
\frac{\binom{N}{M-S}}{M+S+1}
\exp\!\Bigl[-\frac{S(S+1)}{2Nt}\Bigr].
\end{equation}
Comparing with the reference weights
$Q_S\propto(2S+1)^2e^{-AS(S+1)/N}$, where
$A=N/(M+1)+1/(2t)\in[3+1/200,4]$, shows that $P_S/Q_S$ is nonincreasing, so
$P$ gives a smaller expectation to every increasing function than $Q$.  With
$x=(S+1/2)/\sqrt N$ and step $h=1/\sqrt N$, the reference weight is
proportional to $f(x)=x^2e^{-Ax^2}$, since $(2S+1)^2=4Nx^2$ and
$S(S+1)=Nx^2-1/4$ differ from these expressions only by $S$-independent
constants.  For even $N$ the allowed $S$ are integers, so the points $x_S$
are the midpoints of the grid $h\mathbb Z$; for odd $N$ they are
half-integers, so the same $x_S$ are the right endpoints.  In both cases the
sum over $S$ of a bounded-variation $\phi$ differs from $\int_0^\infty\phi$
by at most $h\,\mathrm{TV}(\phi)$, plus a tail that is far below $h$.  For
$m=0,1,2$ and $A\ge3$, the function $x^{m+2}e^{-Ax^2}$ is unimodal, so
$\mathrm{TV}(x^{m+2}e^{-Ax^2})=2\max_x x^{m+2}e^{-Ax^2}\le1$; the total
quadrature error in the numerator below is therefore at most $3h$.  With
$I_m=\int_0^\infty x^m e^{-Ax^2}dx$,
\begin{equation}\label{eq:window-moments}
I_2=\frac{\sqrt\pi}{4A^{3/2}}\ge\frac1{32},\qquad
\frac{I_4}{I_2}=\frac{3}{2A},\qquad
\frac12I_2-I_4=\frac{I_2(A-3)}{2A}\ge\frac1{51200}>3h .
\end{equation}
The drift term $S^2/N=x^2-hx+h^2/4$ contributes
$hI_3-h^2I_2/4>0$, so the quadrature bound gives
$\sum_SQ_S(\tfrac12-S^2/N)>0$.  Hence the reference, and therefore the
Gibbs, value of $\langle\mathbf S^2\rangle/N$ is strictly below $1/2$.  Since
$d\langle\mathbf S^2\rangle/dT$ is proportional to the energy variance and is
nonnegative, the same violation holds for all $t\le b$, in particular on
$[a,b]$, for both parities of $N$.  This gives the claimed failure of full
separability without assuming monotonicity of the fully separable set.

\emph{Certified $N=6$ defect windows.}---For six spin-$1/2$ with the
unnormalized cluster Hamiltonian
$H/J=\sum_{i<j}\mathbf S_i\cdot\mathbf S_j+\varepsilon\,\mathbf S_1\cdot
\mathbf S_2$ and every real $|\varepsilon|\le10^{-5}$, two closed windows of
positive width are certified: for $t\in[1.859199,1.859201]$ the Gibbs state is
strictly PPT across every cut but entangled across the designated $3|3$ cut
carrying the largest $(3/2,3/2)$ block; for
$t\in[2.299999,2.300001]$ it is separable across every cut but not fully
separable.  The windows are disjoint and neither is claimed tight.  In the
first window the certification uses exact angular-momentum coefficients with
rigorous interval arithmetic; after projection onto the $(3/2,3/2)$ block and
averaging over common rotations, neither of which can create $3|3$
entanglement, the Breuer witness $P_2-P_0$ has margin $w_1>10^{-4}$ and norm
one, with $p>3\times10^{-5}$ at the center.  In the second window the
certificate subtracts $\delta I/64$ with $\delta=10^{-3}$, which is dominated
by the smallest Gibbs weight, and the unsubtracted state has a
not-fully-separable witness of margin $w_2>1/5$ and norm $9$.  A Duhamel
estimate with Schatten H\"older gives a trace-norm error below
$8\times10^{-6}$ from each center to its whole rectangle.  The certified
bond defect is isotropic: it changes the Heisenberg exchange on the $1$--$2$
bond by $|\Delta J_{12}|/J\le10^{-5}$ (0.001\%), with operator-norm deviation
$\|\Delta H\|_{\rm op}\le7.5\times10^{-6}J$; it is not an anisotropic
(XXZ-type) spin term.  Here
$t=T/J$ refers to this unnormalized scale, not to the Kac-normalized scale of
the uniform window.

\emph{Experimental status.}---These two windows are model certificates, not
predictions for a material.  The V6 molecule has two triangles rather than
$K_6$ geometry; its reported fitted couplings are about $65$, $7$ and
$0.3\,$K, with same-material bond ratios $0.108$ and $0.0046$ relative to
$65\,$K, while the largest reported relative inhomogeneity is already
$O(1)$.  Thus the certified $10^{-5}$ isotropic bond defect is far more conservative
than existing fits, but is not an extrapolation to V6 and does not identify
the weakest coupling with a single-bond defect.  No material realizing the
$K_6$ defect model is claimed, and the certified windows have not been
verified experimentally.

\end{document}